\PassOptionsToPackage{hidelinks}{hyperref}
\documentclass[%
 aip,
 jap,
 amsmath,amssymb,
 reprint,%
]{revtex4-2}

\usepackage[utf8]{inputenc}
\usepackage[T1]{fontenc}
\usepackage{graphicx}
\usepackage{import}
\usepackage{transparent}
\usepackage{underscore}
\DeclareUnicodeCharacter{03BC}{\ensuremath{\mu}}
\usepackage{xspace}
\usepackage{booktabs}
\usepackage{xcolor}
\usepackage[expansion=false]{microtype}
\usepackage{placeins}

\usepackage{siunitx}
\DeclareSIUnit\dBm{dBm}
\DeclareSIUnit\sample{S}

\usepackage{hyperref}
\usepackage[capitalise]{cleveref}
\crefname{equation}{Eq.}{Eqs.}
\crefname{figure}{Fig.}{Figs.}
\crefname{table}{Table}{Tables}
\crefname{section}{Sec.}{Secs.}
\crefname{subsection}{Sec.}{Secs.}
\crefname{subsubsection}{Sec.}{Secs.}
\Crefname{figure}{Figure}{Figures}
\Crefname{equation}{Equation}{Equations}
\Crefname{section}{Section}{Sections}
\Crefname{subsection}{Section}{Sections}

\newcommand{\umux}{$\mu$Mux\xspace}
\newcommand{\asym}{\alpha}

\newcommand{\AttenAbs}{62.54}
\newcommand{\AttenErr}{0.05}

\newcommand{\HatResBW}{1.02}

\newcommand{\IQDemeanMax}{8}
\newcommand{\IQDemeanMin}{3}

\newcommand{\IQFloor}{2.3}
\newcommand{\IQHighMax}{20}
\newcommand{\IQHighMin}{7}
\newcommand{\IQIdealAllMax}{80}
\newcommand{\IQIdealAllMin}{12}
\newcommand{\IQIdealMax}{52}
\newcommand{\IQIdealMin}{12}

\newcommand{\IQNoiseMed}{1.6}

\newcommand{\IQQsAllMax}{120}
\newcommand{\IQQsAllMin}{12}
\newcommand{\IQQsHigh}{86}
\newcommand{\IQQsLow}{12}
\newcommand{\IQQsMed}{45}

\newcommand{\IQResMaxRound}{9}
\newcommand{\IQResMed}{5.4}
\newcommand{\IQResMin}{4}

\newcommand{\IQTimeFast}{0.66}

\newcommand{\IQTwoMHz}{40}

\newcommand{\LsVal}{24.2}

\newcommand{\NPowerPoints}{106353}
\newcommand{\NSfreq}{1201}
\newcommand{\PextractChip}{-89}

\newcommand{\PlowChip}{-103}
\newcommand{\PoleOneF}{4.53}
\newcommand{\PoleOneQ}{5.6}

\newcommand{\PowerNone}{42}
\newcommand{\PowerRms}{3.4}

\newcommand{\PowerUnexplained}{8}
\newcommand{\PprobeChip}{-88.5}
\newcommand{\PprobePw}{1.40}

\newcommand{\PulseCalRel}{1.9}

\newcommand{\PulseIdealRel}{24}

\newcommand{\PulseNLevels}{36}

\newcommand{\PulsePlateau}{10}

\newcommand{\PulseResRel}{3.2}
\newcommand{\PulseResRelMax}{6.2}

\newcommand{\PulseShift}{-8}

\newcommand{\PulseStaticRel}{28}

\newcommand{\PulseTimeTF}{0.35}

\newcommand{\RampAmp}{269.2}
\newcommand{\RampAmpPhi}{0.946}
\newcommand{\ResBW}{580}

\newcommand{\SFitRel}{2.2}
\newcommand{\SNoiseRel}{0.77}

\newcommand{\SResRel}{2.4}

\newcommand{\SfrOff}{-3.0}

\newcommand{\TimePoint}{0.67}
\newcommand{\TimePowerGrid}{78}
\newcommand{\TimeSweep}{0.8}
\newcommand{\frSim}{5515.958}
\newcommand{\fzero}{5515.689}
\begin{document}  

\title{Time-Domain Simulation of Microwave SQUID Multiplexers using Coupled-Mode Theory}

\author{Luke A. Wanner}
 \email[Author to whom correspondence should be addressed: ]{lawanner@mines.edu}
\affiliation{Department of Physics, Colorado School of Mines, Golden, Colorado 80401, USA}
\author{Morgan Kasch}
\affiliation{Department of Physics, Colorado School of Mines, Golden, Colorado 80401, USA}
\author{John A. B. Mates}
\affiliation{National Institute of Standards and Technology, Boulder, Colorado 80305, USA}
\author{Douglas A. Bennett}
\affiliation{National Institute of Standards and Technology, Boulder, Colorado 80305, USA}
\author{Wouter Van De Pontseele}
\affiliation{Department of Physics, Colorado School of Mines, Golden, Colorado 80401, USA}

\begin{abstract}

Microwave SQUID multiplexers enable the simultaneous readout of many cryogenic detectors by coupling them to a series of flux-tunable resonators, allowing experiments to scale to large detector arrays. Modulating the resonance frequencies with an input flux ramp linearizes the detector response and sets the effective sampling rate. Readout speed is limited by two effects. First, the response time of the resonators is set by the photon loss rates, causing signals above the resonator bandwidth to be attenuated. Second, a transient at each flux-ramp reset causes a fixed dead time that quickly grows to the full period with increasing ramp rate. To predict their response to fast detector signals and to help address these limitations, we present an open-source, Python-based framework for simulating the time-domain dynamics of these resonators. We simulate IQ traces for input flux ramps and square-wave pulses and compare them against measurements of a NIST-fabricated multiplexer. We drive the simulation with flux ramps and pulses passed through the transfer function of the twisted-pair DC flux line, measured independently of the IQ data. With only a steady-state calibration and a fitted time shift, the simulation predicts the IQ dynamics with an rms error eight times smaller than a quasi-static model. Comparison with an ideal flux drive shows that this transfer function primarily sets the transient at each reset in our setup. The framework can therefore guide efforts to reduce transients and design higher-bandwidth resonators, increasing readout speed in multiplexed experiments.

\end{abstract}

\maketitle

\section{Introduction}
\label{sec:intro}

Low-energy searches for new physics, including measurements of
coherent elastic neutrino--nucleus scattering (CE$\nu$NS)~\cite{freedmanCoherentEffects1974, augierRicochetProgress2023, augierResultsPrototype2023}, searches for neutrinoless double-beta decay~\cite{alenkovFirstResults2019, agrawalImprovedLimit2025}, and direct measurements of the neutrino mass~\cite{gastaldoElectronCapture2017}, all gain sensitivity with increasing detector mass. However, detection thresholds of individual detectors increase with mass, leading these experiments to rely on large arrays of low-mass detectors. Sensitive imaging for X-ray spectrometry~\cite{ullomReviewSuperconductingTransitionedge2015}, and the cosmic microwave background~\cite{doberMicrowaveSQUIDMultiplexer2017} also benefit from large pixel arrays. Cryogenic microcalorimeter detectors based on superconducting transition-edge sensors (TESs)~\cite{irwinTransitionEdge2005}, metallic magnetic calorimeters (MMCs)~\cite{kempfPhysicsApplications2018}, and similar platforms have often been the detector of choice for these experiments.

\begin{figure}[tbp]
    \centering
    \def\svgwidth{\columnwidth}
    \graphicspath{{figures/1_Introduction/}}
    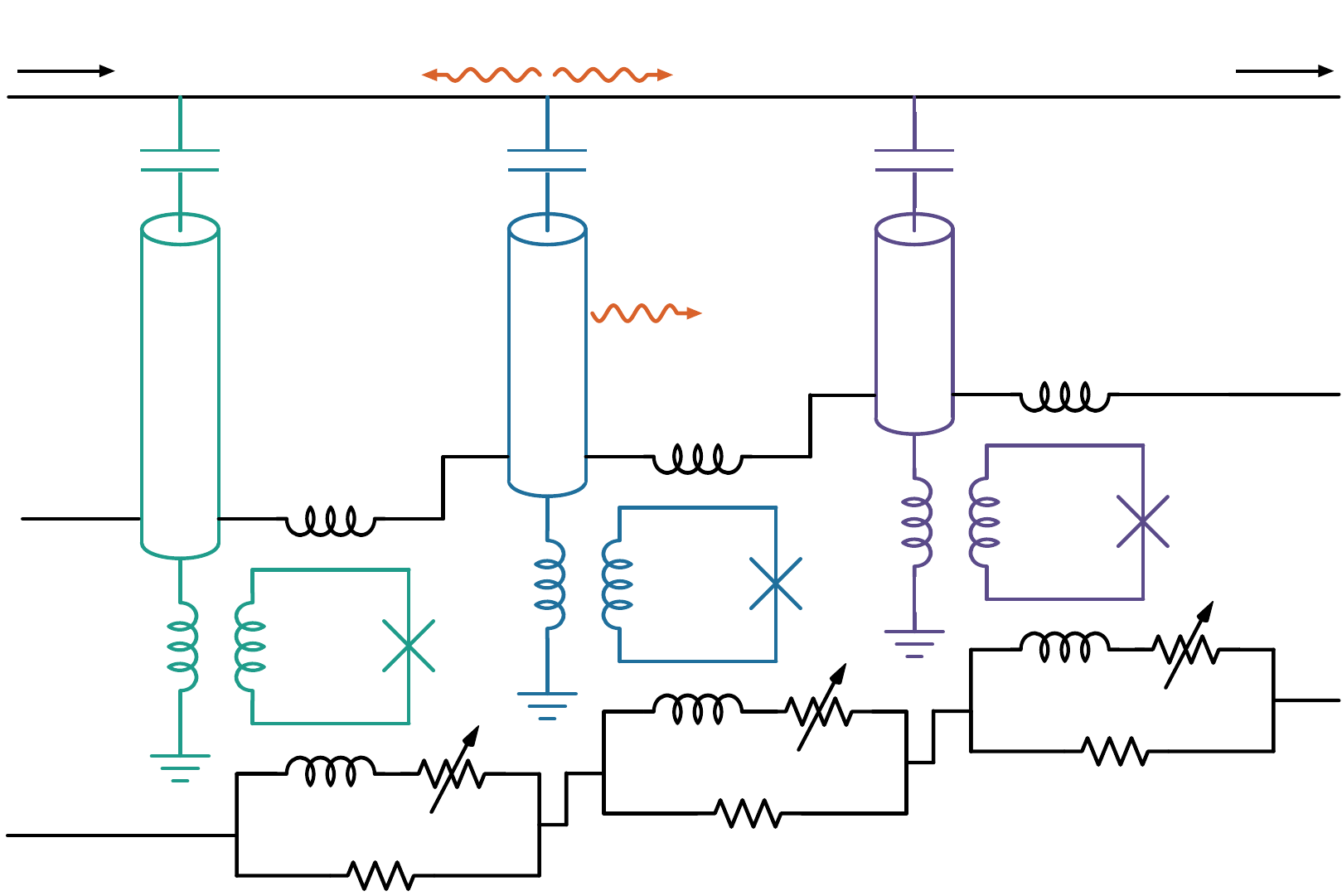
    \caption{Three \umux channels on a common feedline. Each quarter-wave coplanar waveguide (CPW) resonator (with a photon field $a_n$) couples to the feedline through $C_c$ and to an RF-SQUID through $L_c$ and $M_c$; the SQUID also couples to the flux-ramp line ($M_\mathrm{fr}$) and to a TES input coil ($M_\mathrm{in}$), which together set the flux $\Phi$ threading the loop. Orange arrows: cavity photons decay into the feedline at rate $\kappa_c$, half in each direction, and internally at rate $\kappa_i$ (\cref{sec:cmt_theory}).}
    \label{fig:umux_diagram}
\end{figure}

The microwave SQUID multiplexer (\umux) allows the readout of many cryogenic detector channels on a single microwave line by utilizing frequency-domain multiplexing. Each \umux readout channel consists of a quarter-wave coplanar waveguide (CPW) resonator inductively coupled to an RF-SQUID, and capacitively coupled to a common RF feedline \cite{matesMicrowaveSQUIDMultiplexer} as seen in \cref{fig:umux_diagram}. By designing each of the resonators to have a unique frequency $\omega_0$, many channels can be read out simultaneously over a relatively small bandwidth \cite{yuBandwidthAliasingMicrowave2022}.

The SQUID couples to the resonator by screening an inductor terminating the CPW resonator ($L_c$), with some mutual inductance ($M_c$). Because of the non-linear current–phase relation of the SQUID's Josephson junction, this terminating inductor appears as a flux-tunable effective inductance ($L_{\text{eff}}$), related to the flux threading the SQUID as,

\begin{equation}
    \label{eqn:l_eff}
    L_{\text{eff}}(\phi) = L_c - \frac{M_c^2}{L_s} \frac{\lambda \cos(\phi)}{1 + \lambda \cos(\phi)},
\end{equation}

where $\lambda = L_s/L_J$ is the SQUID hysteresis parameter, $L_s$ and $L_J$ are the geometric inductance and Josephson inductance of the SQUID, respectively. Here, $\phi = 2\pi \Phi/\Phi_0$ is the phase difference across the junction, with $\Phi$ the total flux threading the SQUID.

The resonant frequency of each channel is thus dependent on, and periodic with respect to, the input flux to the SQUID~\cite{matesMicrowaveSQUIDMultiplexer}:
\begin{equation}
\label{eqn:f_0}
f_r = f_0 + \frac{4f_0^2}{Z_0} \frac{M_c^2}{L_s} \frac{\lambda \cos(\phi)}{1 + \lambda \cos(\phi)}.
\end{equation}
Here, $f_0$ is the resonant frequency when the SQUID does not load the resonator ($\cos\phi = 0$), and $Z_0$ is the characteristic impedance of the CPW resonator, which we take equal to that of the feedline, $Z_0 = \qty{50}{\ohm}$. Detector signals show up as a shifting of the resonant frequency of the channel they are tied to. However, this frequency shift is highly non-linear for large input signals. In order to linearize the response of the \umux channel, and reduce noise in the readout (such as $1/f$ noise), we use a technique known as flux-ramp modulation. Flux-ramp modulation drives a periodic sawtooth ramp of flux into each resonator's SQUID, causing $L_{\text{eff}}$ to oscillate periodically, and thus the resonance frequency $\omega_r$ to be modulated periodically \cite{matesFluxRampModulationSQUID2012}. The modulation frequency of $\omega_r$ is given by
\begin{equation}
    f_m = n_{\Phi_0} \cdot f_{\text{fr}},
\end{equation}
where $n_{\Phi_0}$ is the amplitude of the flux ramp in number of $\Phi_0$ and $f_{\text{fr}}$ is the frequency of the flux ramp.

As probe tones travel down the feedline and scatter off the \umux resonators, if a probe tone is near resonance with a resonator, it will see a periodic phase shift $\theta(t)$ at a frequency of $f_m$ as the resonance frequency is modulated at a frequency $f_m$. To extract this phase shift, the scattered probe tone is downmixed against a reference local oscillator (LO) tone using an in-phase/quadrature (IQ) demodulator. The $I$ and $Q$ traces on the output of the IQ demodulator are related to the phase shift as,
\begin{equation}
I(t) = A(t) \cos(\theta(t)) \quad \text{and} \quad Q(t) = A(t) \sin(\theta(t)),
\end{equation}
where $A(t)$ is the time-varying amplitude of the outgoing scattered wave and $\theta(t)$ is the flux-ramp modulated phase shift relative to the incoming probe tone. Here, $I$ and $Q$ are proportional to the real and imaginary parts of the complex transmission ($S_{21}$) of the \umux device.  Room-temperature electronics such as field-programmable gate arrays (FPGAs) are typically used to accumulate the total phase shift that occurred during each flux ramp cycle \cite{gardScalableReadoutMicrowave2018,beckerWorkingPrincipleDemonstrator2019,redondoMicrowaveSQUIDMultiplexer2025}, giving a single sample point per modulation period. 

In certain \umux experiments that require high statistics or need to reduce pile-up events, it is advantageous to run the flux ramp as fast as possible, as this sets the effective sampling frequency of the detector signal. However, there are two primary limitations to running the flux ramp at higher frequencies, both treated in detail in Refs.~\onlinecite{yuBandwidthAliasingMicrowave2022,morganExpandingCapability2020,akamatsuSignalReadoutTransitionEdge2022}. First, because it takes time for microwave photons to enter and leave the resonator, the feedline transmission cannot respond instantly to a change in the resonant frequency. It takes time for the response to settle to a new frequency, which is proportional to the ring-up time of the resonator, given by,
\begin{equation}
\tau_r = \frac{2 Q_r}{\omega_r}.
\end{equation}
This lagging response means that as $f_m$
approaches the resonator bandwidth, the modulated signal is attenuated with a roll-off that follows the Lorentzian lineshape of the
resonance. While this transmitted signal lags behind, the resonance frequency, as determined by the SQUID physics, can be tuned much faster, effectively instantly for our cases~\cite{sandbergTuningField2008}.

The second limit to the ramp frequency is the transient produced by non-ideal ramp resets. The DC line that supplies the \umux device with flux ramps has some finite bandwidth, and the ramp reset excites a transient that distorts the start of every ramp. This shows up as a transient oscillation at the ramp reset that disrupts the reconstruction, removing the ability to cleanly extract the phase shift during that fraction of the cycle. The common practice in \umux operation is to discard the signals seen during the time affected by the transient after the reset~\cite{malnouImprovedMicrowave2023,amideiCharacterizationAluminumMicrowave2026}. However, as the ramp frequency increases, the fraction of the period that is affected by this transient approaches $100\%$. 

Both of these effects limit the sampling rate when operating \umux devices. For experiments requiring the measurement of fast pulses, large bandwidth resonators and limited transients are necessary. Designing for fast pulses, either with reduced transients or recovery of the discarded portion of the ramp cycle, requires a model of the transient response of a physical \umux channel that is tested against measurement. 

Existing modeling relevant to \umux readout falls into three broad categories. Full-wave and multiphysics solvers \cite{elkinMultiphysicsNumericalMethods2025,rothMaxwellSchrodingerModelingSuperconducting2023} are accurate, but too slow for rapid parameter-space exploration and simulating many ramp periods. Steady-state models give the flux- and power-dependent resonance of a single channel analytically or numerically \cite{wegnerAnalyticalModelReadout2022, neidigAdvancedMicrowave2026,luoVersatileAnalytical2025}. Time-domain models are either focused on demodulation algorithms \cite{yuSimulationSuite2022}, or approximate the resonator dynamics as a first-order relaxation of $S_{21}$~\cite{schusterSimulationFrameworkMicrowave2023a}. As it stands, an open-source, fully time-domain simulation framework does not exist as a tool for studying flux-ramp transients or above-bandwidth resonator dynamics.

In this paper we present an open-source Python-based framework that solves the time-domain equation of motion for each resonator field directly. The equation is the semi-classical limit of the input-output theory for a driven cavity, equivalent to time-domain coupled-mode theory \cite{haus1984waves,hausCoupledmodeTheory1991}. The equation of motion properly models the power-dependent effects by incorporating the effective inductance described in Ref.~\onlinecite{wegnerAnalyticalModelReadout2022}. We also supply this simulation with a measured flux-ramp line transfer function, to model physical flux-ramp resets. We validate the framework on one channel of a 32-channel NIST multiplexer against the steady-state $S_{21}$ and its power dependence, the IQ response to flux ramps at frequencies up to \qty{2}{\mega\hertz}, and the IQ response to square-wave flux pulses.

\section{Theory}
\label{sec:theory}
\subsection{Effective Lumped-Element Model}
\label{sec:lumped_element}

In order to understand the dependence of the resonator frequency on the non-linearity of the SQUID in the context of a simulation, it is useful to map the CPW quarter-wave resonator to an equivalent lumped element LC model \cite{gaoPhysicsSuperconductingMicrowave,zmuidzinasSuperconductingMicroresonatorsPhysics2012}. For this LC model, the resonant frequency of the channel~\cite{pozar2012microwave, gopplCoplanarWaveguideResonators2008} is given by
\begin{equation}
    \label{eqn:lumped_omega}
    \omega_r = \frac{1}{\sqrt{C_{\text{eff}}\left(L_{\text{res}} + L_{\text{eff}}\right)}},
\end{equation}
where $L_{\text{res}}$ is the equivalent inductance of the CPW resonator and $L_{\text{eff}}$ is the effective flux-tuned terminating inductance of the resonance channel. At $\cos\phi_\text{tot} = 0$ (i.e., $\phi_\text{ext} = \pi/2 + \lambda$), the SQUID does not load the resonator, $L_{\text{eff}} = L_c$, and $\omega_r = \omega_0$. Matching the total energy of the lumped model to that of the channel for the same current through $L_c$ gives the condition $L_{\text{res}} + L_c = \pi Z_0/(4\omega_0)$, which fixes $L_{\text{res}}$. Requiring $\omega_r = \omega_0$ then fixes the effective capacitance to $C_{\text{eff}} = 4/(\pi\omega_0 Z_0)$. This calibrates the lumped-element approximation to the shorted end of the resonator, allowing it to correctly capture the frequency shift, $\Delta f = -4f_0^2\,\Delta L/Z_0$, induced by the coupled RF-SQUID which underlies \cref{eqn:f_0}. In this form, $\omega_r$ varies only through $L_{\text{eff}}$.

$L_{\text{eff}}$ is uniquely determined~\cite{matesMicrowaveSQUIDMultiplexer,wegnerAnalyticalModelReadout2022} by the external and RF-induced flux threading the SQUID. Following Ref.~\onlinecite{wegnerAnalyticalModelReadout2022}, we treat the junction as a pure non-linear inductor, neglecting its capacitance and subgap resistance~\cite{kempfDesignFabrication2017}, and take $\lambda < 1$ so that the SQUID is non-hysteretic ($\lambda$ is written $\beta_L$ in Refs.~\onlinecite{wegnerAnalyticalModelReadout2022,kempfDesignFabrication2017}). The total flux then satisfies
\begin{equation}
    \label{eqn:phi_of_phi_e}
    \phi_{\text{tot}} = \phi_{\text{ext}} + \phi_{\text{rf}}\sin(\omega_d t) - \lambda \sin(\phi_{\text{tot}}),
\end{equation}
where $\omega_d$ is the frequency of the incoming probe tone on the feedline.

In this equation, the RF-induced flux amplitude is related to stored energy in the CPW resonator as,
\begin{equation}
    \label{eqn:phi_rf}
    \phi_{\text{rf}} = \frac{2\pi}{\Phi_0} M_c\sqrt{\frac{8 \omega_r E_r}{\pi Z_0}},
\end{equation}
where $M_c$ is the mutual inductance between the SQUID loop and the loading inductor ($L_c$) \cite{wegnerAnalyticalModelReadout2022,matesMicrowaveSQUIDMultiplexer}. Here, $E_r$ is the photon field energy inside the resonator. The numerical prefactor depends on peak versus peak-to-peak and standing-wave conventions (Ref.~\onlinecite{kempfDesignFabrication2017} has 4 where Ref.~\onlinecite{wegnerAnalyticalModelReadout2022} has 16); because the attenuation $\mathcal{A}$ is fitted in \cref{sec:steady_state}, any such factor is absorbed into $\mathcal{A}$. 

For low input RF powers, $\phi_{\text{rf}} \ll 1$, \cref{eqn:phi_of_phi_e} can be solved without the RF flux term. However, for large RF powers, the RF-induced flux modifies the response of the Josephson junction, and must be accounted for. For these large RF powers, the effective inductance can be calculated by modifying \cref{eqn:l_eff}. Using the series expansion of Ref.~\onlinecite{wegnerAnalyticalModelReadout2022}, we
write the power-dependent effective inductance,
\begin{equation}
    \label{eqn:effective_l}
    L_{\text{eff}}(\phi_{\text{ext}}, \phi_{\text{rf}}) \approx L_c
    - \frac{M_c^2}{L_s}\frac{2\lambda}{\phi_{\text{rf}}}
    \sum_{m,n} p_{m,n},
\end{equation}
with $p_{m,n} = a_{m,n}\lambda^{b_{m,n}}
J_1(c_{m,n}\phi_{\text{rf}})\cos(c_{m,n}\phi_{\text{ext}})$, where the
coefficients $a_{m,n}$, $b_{m,n}$, and $c_{m,n}$ are tabulated in
Ref.~\onlinecite[Table~1]{wegnerAnalyticalModelReadout2022} (36 terms, a 10th-order expansion in $\lambda$, all of which we retain), and $J_1$ is the first-order Bessel function of the first kind. This expansion is only valid for $\lambda < 0.6$~\cite{wegnerAnalyticalModelReadout2022}. Ref.~\onlinecite{neidigAdvancedMicrowave2026} evaluates the same quantity numerically for $\lambda < 1$ and for non-sinusoidal current-phase relations; because the framework only requires $L_\text{eff}(\phi_\text{ext}, \phi_\text{rf})$, that evaluation can replace \cref{eqn:effective_l} directly.

We evaluate \cref{eqn:phi_rf} using the instantaneous energy stored in the resonator, $E_r = |a_n(t)|^2$ (\cref{sec:cmt_theory}). The RF flux therefore follows the resonator field in time. Because the frequency shift of \cref{eqn:effective_l} depends on $\phi_\text{rf}$, the two sides of the resonance are shifted by different amounts at high probe power, producing the asymmetric power-dependent lineshapes described in Ref.~\onlinecite{wegnerAnalyticalModelReadout2022}. 

We make the approximation that the power-dependent flux amplitude can be found at $\omega_r \approx \omega_0$. This removes the dependence of $\phi_{\text{rf}}$ on the instantaneous resonant frequency, so that $\phi_{\text{rf}}$ is set only by the resonator energy $E_r$. This approximation makes the assumption that the total frequency shift of the resonator due to input flux is much smaller than the resonant frequency of the resonator ($\Delta \omega_r \ll \omega_0$). The error associated with this method is on the order of $\Delta \omega_r / \omega_r$; for resonators around the \qty{5}{\giga\hertz} range with a maximum frequency shift of around \qty{1}{\mega\hertz}, this error is on the order of $0.02\%$, which is negligible here.

\subsection{Time-Domain Coupled-Mode Theory}
\label{sec:cmt_theory}
Here, we derive a quantum Langevin equation~\cite{fordQuantumLangevinEquation1988} for the photon field inside a \umux resonator. We use the standard Gardiner--Collett input-output formalism and take a semi-classical approximation to arrive at an equation of motion for the resonator \cite{gardinerInputOutputDamped1985}. This equation of motion is equivalent to classical Coupled-Mode Theory (CMT); we derive it from input-output theory because that formalism is standard for superconducting resonators in circuit QED and is written directly in terms of the feedline fields and loss rates that are measured.

We start by defining the Hamiltonian for the resonator following the approach outlined in Appendix B of Ref.~\onlinecite{girvinCircuitQEDSuperconducting2014}:
\begin{equation}
    \hat{H} = \hat{H}_{\text{sys}} + \hat{H}_{\text{bath}} + \hat{H}_{\text{int}}.
\end{equation}

The bath Hamiltonian, which we use to describe both the external bath and the microwave feedline, is
\begin{equation}
        \hat{H}_{\text{bath}} = \sum_{q} \hbar \omega_{b,q} \hat{b}_q^\dagger\hat{b}_q + \hbar \omega_{d,q}  \hat{d}_q^\dagger\hat{d}_q,
\end{equation}
where $\hat{b}_q$, $\hat{d}_q$ are the annihilation operators for the external bath photons and feedline drive photons respectively, and $\hbar \omega_b$, $\hbar \omega_d$ are their corresponding photon energies.

We define the coupling Hamiltonian (with the rotating wave approximation) as,
\begin{equation}
    \hat{H}_{\text{int}} = -i\hbar \sum_q \left[g_q\hat{a}^\dagger \hat{b}_q + h_q\hat{a}^\dagger \hat{d}_q - \mathrm{h.c.} \right],
\end{equation}
where $g_q$ and $h_q$ are the frequency-dependent coupling constants between the resonator and the respective bath modes, and $\hat{a}$ is the annihilation operator for the resonator photons.

We use the Heisenberg equation of motion given by commuting the resonator photon operator $\hat{a}$ with the full Hamiltonian,
\begin{equation}
    \frac{d\hat{a}}{dt} = \frac{1}{i\hbar}[\hat{a},\hat{H}],
\end{equation}
\begin{equation}
    \frac{d\hat{a}}{dt} = \frac{i}{\hbar} [\hat{H}_{\text{sys}},\hat{a}] - \left[\sum_q g_q \hat{b}_q + \sum_q h_q \hat{d}_q\right].
\end{equation}

We then model the \umux probe tone as an incoming plane wave on the feedline,
\begin{equation}
    \label{eqn:a_in}
    \hat{a}_{\text{in}}(t) = \frac{1}{\sqrt{2\pi\rho}}\sum_q e^{-i\omega_q(t-t_0)}\hat{d}_q(t_0),
\end{equation}
where $\rho$ is the density of states of the electromagnetic modes on the feedline,
and assume there is only dissipation from the resonator into the bath. With these assumptions, and taking the Markov approximation ($\kappa(\omega) = \kappa$) \cite{gardinerInputOutputDamped1985,clerkIntroductionQuantumNoise2010}, it follows that
\begin{equation}
\begin{split}
    -\sum_q h_q \hat{d}_q &= -\frac{\kappa_c}{2} \hat{a} - \sum_q h_q e^{-i\omega_q(t-t_0)}\hat{d}_q(t_0) \\
    &= -\frac{\kappa_c}{2} \hat{a} - \sqrt{\frac{\kappa_c}{2}} \hat{a}_{\text{in}}(t),
\end{split}
\end{equation}

\begin{equation}
    -\sum_q g_q \hat{b}_q = -\frac{\kappa_i}{2} \hat{a},
\end{equation}
where $\kappa_c = \omega_0/Q_c$ and $\kappa_i = \omega_0/Q_i$ are the coupling and internal loss rates, and $\kappa = \kappa_c + \kappa_i = \omega_0/Q_r$ is the total loss rate. These two decay channels are drawn as the orange arrows in \cref{fig:umux_diagram}. The factor of $1/2$ multiplying $\kappa_c$ in the input term arises because a hanger-coupled resonator radiates symmetrically into both propagation directions of the feedline ($\kappa_c/2$ each in \cref{fig:umux_diagram}), so only half of the external coupling connects to the incoming wave.

Now we define the full equation of motion for the resonator,
\begin{equation}
    \frac{d\hat{a}}{dt} = \frac{i}{\hbar} [\hat{H}_{\text{sys}},\hat{a}(t)] - \frac{\kappa}{2} \hat{a}(t) - \sqrt{\frac{\kappa_c}{2}}\hat{a}_{\text{in}}(t).
\end{equation}

To calculate the $[\hat{H}_{\text{sys}},\hat{a}(t)]$ term, the field energy inside the resonator is given by,
\begin{equation}
    \hat{H}_{\text{sys}} = \hbar \omega_r \hat{a}^\dagger\hat{a},
\end{equation}
where $\omega_r = 2\pi f_r$ is the instantaneous tuned resonator frequency, which contains all of the non-linear dynamics of the coupled SQUID. We then enter the frame rotating at the probe frequency $\omega_d(t)$, defining the detuning $\Delta(t) = \omega_d(t) - \omega_r(t)$. In this frame the system Hamiltonian becomes
\begin{equation}
    \hat{H}_{\text{sys}} \to \hbar\left[\omega_r(t) - \omega_d(t)\right]\hat{a}^\dagger\hat{a} = -\hbar\Delta(t)\,\hat{a}^\dagger\hat{a},
\end{equation}
with $\hat{a}$ and $\hat{a}_\text{in}$ now referred to the drive, and the commutator becomes,
\begin{equation}
    [\hat{H}_{\text{sys}},\hat{a}(t)] = \hbar \Delta(t)\hat{a}(t).
\end{equation}
We also take a semi-classical approximation of the photon field, replacing the operator by its expectation value. We take the classical field in the $e^{+i\omega t}$ convention of vector network analyzers (VNAs), $a_n = \langle\hat a\rangle^*$, with the probe phase chosen so that $S_{21}\to1$ off resonance. These choices only flip the sign of the phase of $S_{21}$ and fix its overall reference phase, and they allow parameters fitted to measured $S_{21}$ data to be used directly in the simulation.

The final equation of motion for the photon field inside of a given resonator $n$ is then given by,
\begin{equation}
    \label{eqn:dadt}
    \frac{da_n}{dt} = -i\Delta(t) a_n(t) - \frac{\kappa_n}{2} a_n(t) + \sqrt{\frac{\kappa_{c, n}}{2}}a_{\text{in}}(t).
\end{equation}

The three terms in this equation control how the photon field behaves over time. The detuning term $-i\Delta(t) a_n(t)$, taken in the rotating frame of the probe tone, adds rotation in the complex plane proportional to how far away the resonance frequency is from the driving probe tone. The second term is the loss term, specifying the rate at which photons leak out of the resonator through the two coupling channels with $\kappa = \kappa_i + \kappa_c$. The final term is the driving term that feeds the resonator with photons at the rate $\kappa_c$. The square root in the drive term coefficient stems from $|a_{\text{in}}(t)|^2$ being in units of Watts rather than Joules like $|a_{n}(t)|^2$.

Using this equation, we can examine specific quantities important for physical \umux measurements. The outgoing wave on the feedline can be found as the difference between the input wave on the feedline and the field reradiated by each resonator in the chain. For resonators well separated in frequency space relative to their bandwidth, each resonator is driven by $a_\mathrm{in}$, and each of the channels act as a cascading notch filter.

\begin{equation}
    \label{eqn:aout}
  a_\mathrm{out}(t) = a_\mathrm{in}(t)\prod_{n=1}^{N}\left[1-\frac{e^{i\asym_n}}{\cos\asym_n}
  \sqrt{\frac{\kappa_{c,n}}{2}}\,\frac{a_n(t)}{a_\mathrm{in}(t)}\right].
\end{equation}

The factor $e^{i\asym_n}/\cos\asym_n$ accounts for the asymmetries in the resonator transmission profiles. The above assumes coupling to an ideal, matched feedline, and thus uses real-valued coupling constants. In practice, impedance mismatches and other non-idealities make the effective external coupling complex, $\hat{Q}_c = |\hat{Q}_c|e^{-i\asym}$, where $\asym$ is the asymmetry angle. This rotates the resonance circle in the complex plane by the angle $\asym$ about its off-resonant point, and enlarges the diameter by $1/\cos\asym$ \cite{khalilAnalysisMethodAsymmetric2012}. Only the real part sets the rate at which energy leaks into the feedline, so we take $\kappa_c = \omega_0\,\mathrm{Re}\{\hat{Q}_c^{-1}\} = \omega_0\cos\asym/|\hat{Q}_c| \equiv \omega_0/Q_c$
in \cref{eqn:phi_rf,eqn:dadt}, where $Q_c = |\hat{Q}_c|/\cos\asym$ is the coupling quality factor of the diameter correction method (DCM). Because each resonator is driven by $a_\mathrm{in}$ rather than by the field
transmitted past the resonators upstream of it, \cref{eqn:aout} neglects interaction
between channels, as well as other crosstalk mechanisms such as direct coupling
between neighboring resonators \cite{matesCrosstalkMicrowaveSQUID2019}. This is
justified when the channel spacing ($\approx \qty{6.8}{\mega\hertz}$ for the device used in this work) is
large compared to the resonator linewidths ($\kappa/2\pi \lesssim \qty{1}{\mega\hertz}$ for the
channels studied here).

Now, the transmission coefficient for a given probe tone frequency can be defined as,
\begin{equation}
    \label{eqn:s21_equation}
    S_{21} = \frac{a_{\text{out}}(t)}{a_{\text{in}}(t)},
\end{equation}
and the probe tone power is defined as,
\begin{equation}
    \label{eqn:power_eqn}
    P_d =|a_{\text{in}}(t)|^2.
\end{equation}

In steady state, \cref{eqn:dadt,eqn:aout} give, for a single resonator,
\begin{equation}
    \label{eqn:s21_ss}
    S_{21}(\Delta) = 1 - \frac{Q_r}{|\hat{Q}_c|}\,
    \frac{e^{i\asym}}{1 + 2iQ_r\,\Delta/\omega_r},
\end{equation}
which is the asymmetric notch of Refs.~\onlinecite{khalilAnalysisMethodAsymmetric2012,probstEfficientRobustAnalysis2015}. This fixes every sign and normalization above: parameters fitted to measured $S_{21}$ with those routines enter \cref{eqn:dadt} unchanged.

By taking the semi-classical limit of the input-output equations, we have arrived at a system of differential equations that is identical to classical temporal coupled-mode theory \cite{hausCoupledmodeTheory1991,haus1984waves}. The input-output form is convenient rather than more fundamental: it is written directly in terms of the incident and transmitted feedline fields and of the loss rates $\kappa_c$ and $\kappa_i$, so that the quality factors and asymmetry angle obtained from a standard fit of measured $S_{21}$ enter \cref{eqn:dadt} without conversion, as \cref{eqn:s21_ss} makes explicit. The non-linearity of the SQUID enters only through the instantaneous resonant frequency $\omega_r(t)$ of \cref{sec:lumped_element}, evaluated at each time step; this is the same approximation made by the steady-state and time-trace models of Refs.~\onlinecite{wegnerAnalyticalModelReadout2022,schusterSimulationFrameworkMicrowave2023a}.

Single-mode equations of this form are standard for driven resonators with time-dependent parameters \cite{haus1984waves,clerkIntroductionQuantumNoise2010,linReadoutFidelityEnhancement2026}, and the first-order dynamic resonator approximation of Ref.~\onlinecite{schusterSimulationFrameworkMicrowave2023a} (their Eq.~A23, with $\kappa/2 = \pi\Delta f_\mathrm{BW}$) and the reduced model of Ref.~\onlinecite{beckerMaximizingMultiplexing2016} share its single-pole structure. The difference here is in how the equation is used. We integrate the field equation directly rather than stepping $S_{21}$ toward its quasi-static value once per sample, so that the RF flux of \cref{eqn:phi_rf}, and with it $\omega_r(t)$, follows the resonator energy $|a_n(t)|^2$ through the transient; we drive it through the measured transfer function of the flux-ramp line (\cref{sec:flux_ramp_tf}); and we compare the result with measured transients. In the following sections we describe the framework that solves \cref{eqn:dadt} for each resonator, and test it against fast flux-ramp and pulse inputs to the coupled SQUID. The complementary case, crosstalk through flux-ramp modulation and demodulation
with a quasi-static resonator, is treated in Ref.~\onlinecite{grohCrosstalkEffects2024};
combining the two is left to future work.

\section{Time-Domain Simulation Framework}
\label{sec:sim_framework}
\subsection{Initial Conditions and Parameter Extraction}

Here, we outline the implementation of this theoretical model using a Python-based framework, which is publicly available~\cite{wannerMicrowaveMultiplexingCode2026}. The goal of this framework is to instantiate and solve the equation of motion (\cref{eqn:dadt}) for each resonator in a given \umux chain. We can then extract physical information such as $S_{21}(t)$.

The framework begins by constructing a virtual \umux device which acts as the primary software interface. The virtual device is uniquely determined through a single configuration file, a \texttt{.toml} file holding all linear and non-linear parameters for each resonator (e.g., frequencies, $Q$-factors, and SQUID parameters). To implement a simulation, the user provides the framework with a specified time array, the initial photon state, $a_n(0)$, for each resonator, the probe tone state ($a_{\text{in}}$ and $f_d$), and the configuration file holding all parameters for the \umux device.

This framework utilizes an object-oriented approach allowing the user to set the precise flux inputs of each RF-SQUID, such as flux ramps and detector pulses. It does this through the use of dedicated flux lines, defined with individual mutual inductances (e.g., $M_\text{fr}$, $M_\text{in}$).

\subsection{Equation of Motion and Non-Linear Dynamics}

At each time step, the framework evaluates the three terms of \cref{eqn:dadt}. The loss and drive terms are found directly by asking the virtual \umux device for the calculated $\kappa_n$ and $\kappa_{c,n}$ (computed from the fitted $Q_i$, $|\hat{Q}_c|$, asymmetry angle $\asym$, and $\omega_0$). The detuning term ($-i\Delta (t) a_n(t)$) is the most intensive step, and requires evaluating $\Delta(t) = \omega_d(t) - \omega_r(t)$ for every time step, with the non-linear effects of the RF-SQUID being contained in the instantaneous resonant frequency ($\omega_r(t)$).

To solve $\omega_r(t)$ without the computational overhead of a full convergent solution, we utilize the approximations made in \cref{sec:lumped_element}. First, for each RF-SQUID, we sum the contributions from each of the flux lines, at each time step, into a total external flux $\phi_\text{ext}$. We also calculate the RF dependent flux $\phi_\text{rf}$ (\cref{eqn:phi_rf}), with $E_r = |a_n(t)|^2$, and the assumption described in \cref{sec:lumped_element} ($\omega_r \approx \omega_0$).

From here, the effective inductance can be found through \cref{eqn:effective_l} using the tabulated coefficients $a_{m,n}$, $b_{m,n}$, and $c_{m,n}$. The instantaneous resonant frequency is then found through \cref{eqn:lumped_omega}. This method allows us to avoid solving the transcendental equation (\cref{eqn:phi_of_phi_e}), while properly accounting for any power-dependent flux effects with minimal error.

\subsection{Time-Domain Numerical Integration}

In order to arrive at a solution for the photon field $a_n(t)$ at every time step, the solver treats \cref{eqn:dadt} as an initial value problem, and numerically integrates the equation using the \texttt{scipy.integrate} module \cite{virtanenSciPyFundamental2020}. The solver uses as default the Backward Differentiation Formula (BDF) method, however, the framework allows the user to choose from the other methods included with the \texttt{scipy.integrate} module. Once the solver arrives at a solution for the entire time array, the framework can compute the physically relevant quantities such as $S_{21}(t)$ from \cref{eqn:aout,eqn:s21_equation}, and the corresponding $I(t)$ and $Q(t)$ traces.

Because \cref{eqn:dadt} is solved in the rotating frame of the probe tone, these simulations run in seconds on a single CPU core. The step size is set by the resonator ring-up time ($\tau_r = 2/\kappa \approx \qty{0.55}{\micro\second}$) and the flux dynamics rather than by the \qty{5.5}{\giga\hertz} carrier, so each step spans many carrier periods. All run times quoted here are wall-clock times on one core of an Intel Core i7-12700, taken as the median of repeated runs. A steady-state point takes about \qty{\TimePoint}{\milli\second}, so the \NSfreq-point frequency sweep of \cref{sec:steady_state} takes \qty{\TimeSweep}{\second} and its \NPowerPoints-point power grid about \qty{\TimePowerGrid}{\second}. A single flux-ramp period at ramp rates above \qty{100}{\kilo\hertz} takes under \qty{\IQTimeFast}{\second} (\cref{sec:iq_response}), and a \qty{40}{\micro\second} pulse record takes \qty{\PulseTimeTF}{\second} (\cref{sec:pulses}). Most of this cost comes from the ringing of the flux line after each reset (\cref{sec:flux_ramp_tf}), which forces shorter time steps.

\section{Measurements}
\label{sec:measurements}

\subsection{Hardware Setup}
\label{sec:hardware}
In this paper we validate the aforementioned simulation framework by making measurements of a physical \umux device and simulating the time-domain response. Here we use a \umux device designed and manufactured at the National Institute of Standards and Technology (NIST). The device is a 32-channel \umux with Niobium (Nb) CPW resonators. The \umux chip is housed inside  a gold-plated copper box. For the measurements discussed here, the TESs bonded to the \umux chip were not active. Any measurements of resonator dynamics discussed here were performed on a resonator without a coupled TES.

\begin{figure}[tbp]
    \centering
    \def\svgwidth{\columnwidth}
    \graphicspath{{figures/4_Characterization/}}
    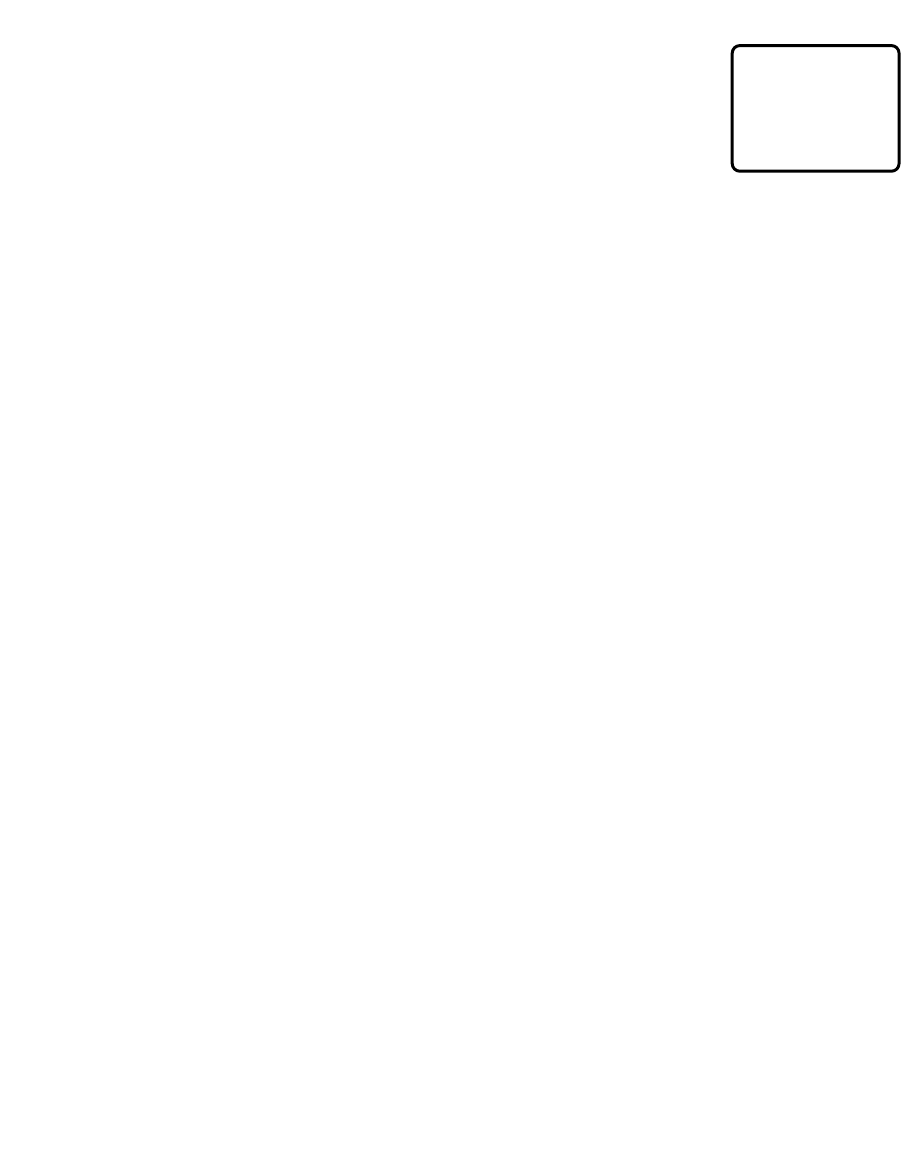
    \caption{Diagram of physical hardware setup for homodyne measurement. ZCU216 generates both the LO tone and the flux-ramp bias. RF line into fridge passes a calibrated total attenuation, including cable loss, of $\mathcal{A} = \qty{\AttenAbs}{\decibel}$ (\cref{sec:steady_state}) and Eccosorb CR-110 absorptive filter on the input line at \qty{10}{\milli\kelvin}, before the \umux device. Returning path goes through 2 LNF\_ISC4\_12A cryogenic isolators, the LNF-LNC4\_8F HEMT and room temperature amplifiers. Amplified LO and returning RF signals are analog mixed in a Polyphase \qtyrange{4}{8}{\giga\hertz} demodulator. I and Q signal traces are digitized with a Spectrum M2p 16-bit digitizer. The flux-ramp twisted pair is passed through a QFilter-II low-pass filter with a cutoff at \qty{225}{\mega\hertz} to remove high-frequency noise. The purple box represents the components that are replaced by the Keysight P5004B VNA for characterization measurements.}
    \label{fig:homodyne_schematic}
\end{figure}

We operate our device inside the mixing chamber of a Maybell Fridge Plus, with a base temperature around \qty{10}{\milli\kelvin}. \Cref{fig:homodyne_schematic} demonstrates the different stages in our fridge, and the cryogenic and room-temperature electronics including amplifiers, IQ demodulator, digitizer, and ZCU216 FPGA. We use the ZCU216 RFSoC evaluation board, housed inside the QICK box and running QICK-powered firmware \cite{stefanazziQICKQuantumInstrumentation2022}. We use the ZCU216 to generate flux-ramp current signals with the DC generation board. The flux-ramp signals (typically $\mathcal{O}(\qty{100}{\kilo\hertz})$ frequency sawtooth waves) are sent down the fridge on a DC twisted pair and pass through a QDevil QFilter-II low-pass filter, with a cutoff frequency of \qty{225}{\mega\hertz}. This filter helps to remove high-frequency RF noise and is mounted on the \qty{3}{\kelvin} stage. The ramp signal is then sent further down into the flux-ramp input coils of the \umux device.

Parallel to the flux-ramp output, we generate the GHz frequency probe tones with the ZCU216 Balun-Out daughter board. These tones are split into two paths using a \qty{3}{\decibel} splitter. One branch of the splitter is sent into the LO port of a Polyphase AD4080B IQ demodulator, with sufficient amplification to achieve \qty{4}{\dBm} power at the LO port. The second branch of the splitter is sent into the fridge, where it passes through \qty{56}{\decibel} of discrete attenuators, and an Eccosorb CR-110 absorptive filter, before entering the \umux feedline input. Including cable losses, the total attenuation is $\mathcal{A} = \qty{\AttenAbs \pm \AttenErr}{\decibel}$, calibrated in \cref{sec:steady_state}; every power quoted at the chip uses this value.

The feedline output of the \umux device is passed through two LNF \qtyrange{4}{12}{\giga\hertz} isolators, each with \qty{20}{\decibel} isolation, mounted on the \qty{10}{\milli\kelvin} stage, amplified by the LNF \qtyrange{4}{8}{\giga\hertz} high-electron-mobility transistor (HEMT) amplifier mounted on the \qty{3}{\kelvin} stage, with an average gain of \qty{44}{\decibel}, and passed out of the fridge. From here it is amplified by room-temperature amplifiers to the operating power of the demodulator, and sent into the RF port of the demodulator. The $I$ and $Q$ ports of the demodulator are directly sent into a Spectrum M2p 16-bit digitizer.

\subsection{Characterization and Parameter Extraction}
\label{sec:characterization}
Here we outline several measurements made to characterize the NIST \umux including $S_{21}$, input flux response curves, and RF induced power-dependent effects on the channel response. We use these measurements to extract relevant parameters necessary for establishing a virtual \umux device for simulation. Transmission ($S_{21}$) spectra are measured by replacing the RF input and output lines (the purple box in \cref{fig:homodyne_schematic}) to the fridge with a Keysight P5004B VNA to perform frequency sweeps. The 32 resonances lie between about 5.51 and \qty{5.72}{\giga\hertz} with a mean spacing of \qty{6.8}{\mega\hertz}. These full-chip measurements were taken in an earlier cooldown; the parameters used in the simulations (\cref{tab:res2_params}) come from sweeps of a single resonator taken alongside the time-domain measurements of \cref{sec:results}.

Fitting the $S_{21}$ response of each of the 32 resonators using the procedure
outlined in Refs.~\onlinecite{gaoPhysicsSuperconductingMicrowave, probstEfficientRobustAnalysis2015}
provides the loaded quality factor $Q_r$, the coupling magnitude $|\hat{Q}_c|$, and the
asymmetry angle $\asym$ required for the simulation. 

\begin{figure}[tbp]
    \centering
    \includegraphics[width=\columnwidth]{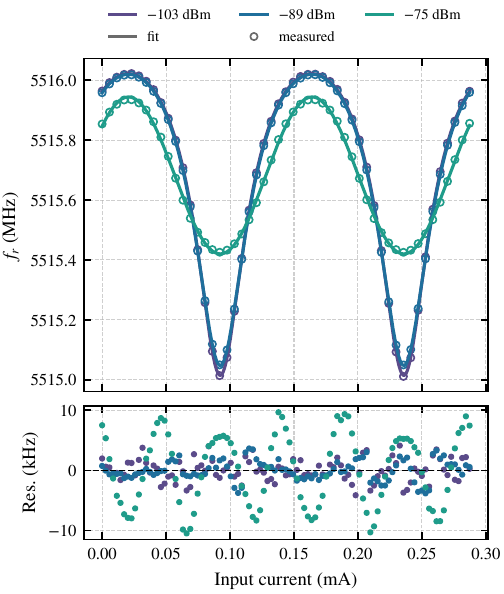}
    \caption{Measured flux response (markers) and non-linear numerical fits (solid lines) for a single multiplexer channel (resonator 2) at three distinct probe tone powers. Bottom: measured minus fit. Powers are at the device, using the calibrated attenuation $\mathcal{A} = \qty{\AttenAbs}{\decibel}$. }
    \label{fig:power_dependent_flux}
\end{figure}

Using the same VNA measurement setup, we bias the flux-ramp input coils using a Yokogawa DC voltage source. With this setup, we can perform sweeps of input flux into the SQUIDs. Doing this allows us to fit the flux-dependent resonant frequency (\cref{eqn:f_0}), providing the rest of the necessary parameters ($f_0$, SQUID parameters, mutual inductance). This fit assumes a SQUID self-inductance of $L_s = \qty{\LsVal}{\pico\henry}$ for our specific \umux device, which is the NIST design value.  An example fit of the frequency response curve, using resonator 2, the second in frequency (with $f_0 = \qty{\fzero}{\mega\hertz}$, \cref{tab:res2_params}) at different input probe tone powers at the chip is shown in \cref{fig:power_dependent_flux}.

Here, we define trapped flux as the initial offset flux of any given SQUID. Because resonator 2 is the channel used for the measurements presented here, the extracted parameters for this resonator are given in \cref{tab:res2_params}.

\begin{table}[tbp]
    \centering
    \caption{Parameters of resonator 2 used in every simulation. $Q_r$, $Q_c$ and $\asym$ come from the $S_{21}$ circle fit of Sec.~\ref{sec:characterization} at $\PextractChip$\,dBm at the device; $Q_c = |\hat{Q}_c|/\cos\asym$ is the DCM coupling quality factor. The RF-SQUID parameters come from the flux-response fit of Eq.~\eqref{eqn:f_0} at $\PlowChip$\,dBm, where the RF dressing is negligible, and the simulation adds the dressing from the stored energy (Sec.~\ref{sec:steady_state}); $L_s$ is fixed. Only the operating point, $f_0$ and the trapped flux $\phi_\mathrm{tr}$, is taken separately for each measurement day, since it shifts between cooldowns: Sep.~26 (Secs.~\ref{sec:steady_state} and~\ref{sec:iq_response}) and Oct.~4 (Sec.~\ref{sec:pulses}). It does not depend on the power of the flux sweep: on Sep.~26, from $\PlowChip$\,dBm to $-85$\,dBm, $f_0$ moves by less than 0.4\,kHz and the flux offset by less than $3\times10^{-4}\,\Phi_0$. $\phi_\mathrm{tr}$ follows the convention of Fig.~\ref{fig:power_dependent_flux}, measured from the $\phi=\pi/2$ point.}
    \label{tab:res2_params}
    \small
    \setlength{\tabcolsep}{3pt}
    \begin{tabular}{@{}l l r r@{}}
        \toprule
        Parameter & Symbol & \multicolumn{2}{c}{Value} \\
        \midrule
        \multicolumn{4}{@{}l}{\emph{Resonator}} \\
        Loaded quality factor & $Q_r$ & \multicolumn{2}{c}{9515} \\
        Coupling quality factor & $Q_c$ & \multicolumn{2}{c}{10475} \\
        Asymmetry angle & $\asym$ (rad) & \multicolumn{2}{c}{$-0.086$} \\
        Characteristic impedance & $Z_0$ ($\Omega$) & \multicolumn{2}{c}{50} \\
        \addlinespace
        \multicolumn{4}{@{}l}{\emph{RF-SQUID}} \\
        Geometric inductance & $L_s$ (pH) & \multicolumn{2}{c}{24.2} \\
        Hysteresis parameter & $\lambda$ & \multicolumn{2}{c}{0.339} \\
        Mutual, SQUID--resonator & $M_c$ (pH) & \multicolumn{2}{c}{3.62} \\
        Mutual, flux-ramp line & $M_\mathrm{fr}$ (pH) & \multicolumn{2}{c}{14.41} \\
        \addlinespace
        \multicolumn{2}{@{}l}{\emph{Operating point}} & Sep.~26 & Oct.~4 \\
        Bare resonant frequency & $f_0$ (MHz) & 5515.689 & 5515.305 \\
        Trapped flux & $\phi_\mathrm{tr}$ (rad) & $-2.811$ & $-2.675$ \\
        \bottomrule
    \end{tabular}
\end{table}

\subsection{Flux-Ramp Transfer Function}
\label{sec:flux_ramp_tf}

Because this framework requires an input current signal into the RF-SQUIDs, it is important to characterize any non-idealities introduced between the signal generator and the device. We found that the flux line does not deliver the nearly ideal sawtooth that is generated by the ZCU216, and contains parasitic reactances which cause resonant effects and ringing in the sharp transitions of the sawtooth or square-wave pulses. As seen in \cref{sec:results}, this ringing is the dominant source of transient effects that follow each flux-ramp reset. To obtain an effective transfer function that can be applied to simulated current signals, we measured the differential impedance of the flux-ramp input using the Keysight P5004B VNA. The two terminals of the input-coil twisted pair were connected to the center conductors of the two VNA ports, and the fridge housing was grounded to the port outer conductors, so that the pair forms a single differential port.

Treating the two VNA ports as one balanced port, the differential-mode reflection coefficient and the differential impedance are \cite{bockelmanCombinedDifferentialCommonmode1995a}
\begin{equation}
\label{eqn:diff_impedance}
\begin{aligned}
S_{dd} &= \tfrac{1}{2}\left(S_{11} - S_{12} - S_{21} + S_{22}\right), \\
Z_{dd} &= 2Z_0\,\frac{1 + S_{dd}}{1 - S_{dd}},
\end{aligned}
\end{equation}
where $Z_0 = \qty{50}{\ohm}$ is the reference impedance of each VNA port.

For our setup, this differential impedance was measured on the bare ports, with a resistance of \qty{12}{\ohm}. However, we operate the flux ramp with an additional series resistor ($R = \qty{1.971}{\kilo\ohm}$), so the source sees a total impedance $R + Z_{dd}(s)$ during actual operation. The natural frequencies of the driven circuit are thus the zeros of the total impedance,
\begin{equation}
\label{eqn:line_poles}
R + Z_{dd}(p_k) = 0,
\end{equation}
with signals on the flux line decaying at these complex frequencies $p_k$. We extract $p_k$ by fitting a rational function to the measured $R + Z_{dd}$ between \qty{80}{\kilo\hertz} and \qty{40}{\mega\hertz} with the AAA algorithm \cite{nakatsukasaAAAAlgorithmRational2018}. Because a one-port measurement does not determine the zeros of the coil current, we assume an all-pole transfer function, normalized to full source current at DC:
\begin{equation}
\label{eqn:transfer_func}
H(s) = \prod_k \left(1 - \frac{s}{p_k}\right)^{-1}, \qquad H(0) = 1.
\end{equation}

\begin{figure}[tbp]
    \centering
    \includegraphics[width=\columnwidth]{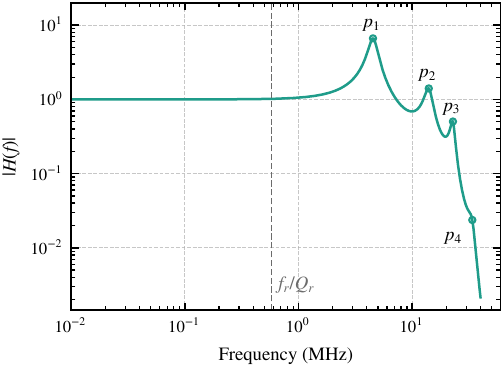}
    \caption{Magnitude of the flux-line transfer function $H(f)$ from source current to coil current at the RF-SQUID, \cref{eqn:transfer_func}, with the poles of \cref{tab:flux_line_poles}. This is defined as the ratio between the coil current and the source current amplitudes at different frequencies. Open circles: $|H|$ at the frequencies of the poles $p_1$ to $p_4$. Dashed line: resonator bandwidth $f_r/Q_r$. }
    \label{fig:flux_line_tf}
\end{figure}

The extracted poles are listed in \cref{tab:flux_line_poles}, and $|H(f)|$ is shown in \cref{fig:flux_line_tf}. The dominant pole $p_1$, at \qty{\PoleOneF}{\mega\hertz} with $Q = \PoleOneQ$, produces the ringing that follows each flux-ramp reset. All four poles lie well above the resonator bandwidth $f_r/Q_r = \qty{\ResBW}{\kilo\hertz}$, where $|H| = \HatResBW$, so the resonator ring-up dynamics are not limited by this transfer function. Since $H$ is fixed entirely by the VNA measurement, with no parameters fitted to the IQ data, the comparisons in \cref{sec:results} test it independently.

\begin{table}[tbp]
    \centering
    \caption{Poles of the flux-line transfer function $H(f)$ (Fig.~\ref{fig:flux_line_tf}), extracted as the roots of $R + Z_{dd}(s)$ from the rational fit to the measured differential impedance, compared with the bandwidth of the resonator. Each pole is written $p_k = 2\pi\left(-f_k/2Q_k + i f_k\right)$, and $\tau = Q/\pi f$ is the $1/e$ amplitude decay time of each mode; for the resonator this is the ring-up time $\tau_r = 2Q_r/\omega_r$. Resonator values are from Table~\ref{tab:res2_params} (Sep.~26), at a probe power of $\PextractChip$\,dBm at the device. $p_4$ lies near the upper edge of the 80\,kHz to 40\,MHz fit window.}
    \label{tab:flux_line_poles}
    \small
    \setlength{\tabcolsep}{4pt}
    \begin{tabular}{@{}l r r r r@{}}
        \toprule
         & $f$ (MHz) & $Q$ & $\tau$ (ns) & $|H(f)|$ \\
        \midrule
        Resonator BW, $f_r/Q_r$ & 0.580 & 9515 & 549 & 1.02 \\
        \addlinespace
        $p_1$ & 4.53 & 5.6 & 395 & 6.7 \\
        $p_2$ & 14.02 & 6.2 & 142 & 1.4 \\
        $p_3$ & 22.88 & 11.3 & 157 & 0.50 \\
        $p_4$ & 33.89 & 7.4 & 70 & 0.024 \\
        \bottomrule
    \end{tabular}
\end{table}

We measured the direct sawtooth wave generated by the ZCU216 using the Spectrum M2p digitizer at the fridge input, under load from the flux line, sampling at \qty{40}{\mega\sample\per\second} for flux-ramp frequencies from \qty{1}{\kilo\hertz} to \qty{2}{\mega\hertz}. We averaged over all frequencies of generated ramp to extract an average ramp amplitude of \qty{\RampAmp}{\milli\volt}, which combined with the \qty{1.983}{\kilo\ohm} resistance of the series flux-ramp input coil and bias resistor, yields an amplitude of $\RampAmpPhi\,\Phi_0$ as seen by resonator 2, described in \cref{sec:characterization}. This averaged amplitude is the nominal amplitude used for the ideal current ramps used as input to the simulation framework in \cref{sec:results}. The measured source voltage closely follows the ideal sawtooth, including through the reset; the coil current itself is not measured, and the ringing that $H(f)$ predicts after each reset is shown in \cref{sec:iq_response}.
\section{Results}
\label{sec:results}

In this section we simulate the response of the resonator described in \cref{sec:measurements}, comparing the simulation to the measured response in both the steady-state regime and the time-dependent regime. For the steady-state case, we reproduce the $S_{21}$ lineshape, and show the power dependence of the resonant frequency shift. For the two time-dependent tests---injected flux ramps and square-wave pulses---we compare the measurements with three models: the quasi-static model (the steady-state $S_{21}$ evaluated at the instantaneous flux); the ideal-drive simulation (the CMT simulation driven by the ideal flux waveform); and the filtered-drive simulation (the same, with the waveform filtered through the flux-line transfer function $H(f)$). 

The simulation produces $S_{21}$, while the IQ demodulator outputs voltages that differ from it by the gain, phase, and offset of the readout chain. We compare the two in a common frame in which the quasi-static resonance circle has unit radius and is centered at the origin, with the middle of the steady-state arc on the $+x$ axis. The readout gain and offset are fitted once, by least squares, to steady-state data only. We report the error as $\epsilon = \mathrm{rms}\,|w_\mathrm{meas} - w_\mathrm{sim}|$ in units of the circle radius, where $w$ is a trace in the complex plane. 

\subsection{Steady-State Response}
\label{sec:steady_state}

\begin{figure}[tbp]
    \centering
    \includegraphics[width=\columnwidth]{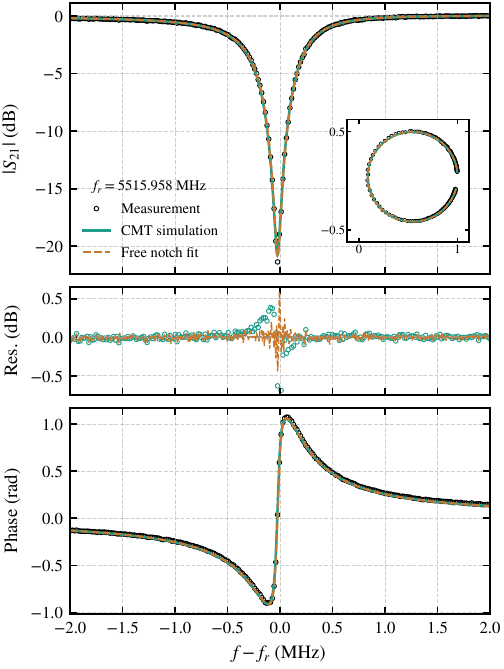}
    \caption{Measured (open markers) and simulated (teal) steady-state transmission of resonator 2, with a notch model fitted freely to this trace (dashed orange), versus detuning from the simulated resonance $f_r = \qty{\frSim}{\mega\hertz}$, which differs from $f_0$ (\cref{tab:res2_params}) by the trapped flux. Top: magnitude; inset, the complex $S_{21}$ plane. Middle: residual of the magnitude, measured minus CMT (teal) and minus the notch fit (orange). Bottom: delay-corrected phase.}
    \label{fig:s21_cmt}
\end{figure}

We simulate single-frequency probe tones, and look at the value of the photon field $a_n(t)$ long after the field has settled. Defining the $S_{21}$ using \cref{eqn:s21_equation}, and the probe tone power using \cref{eqn:power_eqn}, we simulate the steady-state $S_{21}$ at \NSfreq{} different probe tone frequencies, at the extraction power of \cref{tab:res2_params} (\qty{\PextractChip}{\dBm} at the chip) as seen in \cref{fig:s21_cmt}. Within \qty{\pm 1.5}{\mega\hertz} of resonance, the rms difference between the
measured and simulated $S_{21}$ is \SResRel\% of the radius of the resonance circle. A notch model fitted freely to this trace alone does only slightly better
(\SFitRel\%), and the VNA noise is \SNoiseRel\%. The simulated resonance
is offset by \qty{\SfrOff}{\kilo\hertz} from the measured one. Because the resonator parameters of \cref{tab:res2_params} were extracted from this same
sweep, \cref{fig:s21_cmt} is a consistency check of the configuration and of the CMT steady-state simulation rather than a prediction. 

\begin{figure}[tbp]
    \centering
    \includegraphics[width=\columnwidth]{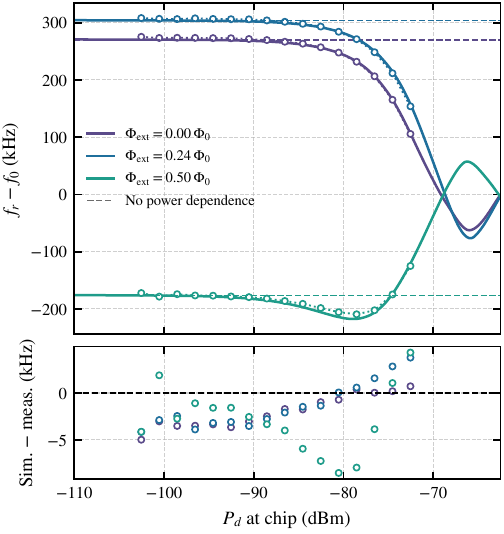}
    \caption{Simulated (lines) and measured (open markers) power dependence of the resonant frequency shift at three flux biases, with the measured powers referred to the chip by the fitted attenuation $\mathcal{A} = \qty{\AttenAbs}{\decibel}$. Dashed: no power dependence, the simulated resonance at the lowest measured power held at every power (\qty{\PowerNone}{\kilo\hertz} rms, against \qty{\PowerRms}{\kilo\hertz} for the CMT). Bottom: simulated minus measured. Measurements extend to \qty{-73}{\dBm}; the simulation above that power is unvalidated and shown only to indicate the shape. }
    \label{fig:power_dependence}
\end{figure}

We also test the power-dependent effective inductance of \cref{eqn:effective_l} and the $\omega_r \approx \omega_0$ approximation of \cref{sec:lumped_element}. To do this, we measured the resonance frequency at three flux biases over a range of probe tone powers, and compare it against a simulated steady-state sweep over $P_d$ (\cref{fig:power_dependence}). A single parameter, the attenuation $\mathcal{A}$ between the fridge input and the chip, is fitted by least squares, giving $\mathcal{A} = \qty{\AttenAbs \pm \AttenErr}{\decibel}$; this calibrated attenuation is used for every chip power in this paper. The fit leaves an rms residual of \qty{\PowerRms}{\kilo\hertz}, against \qty{\PowerNone}{\kilo\hertz} for a model with no power dependence, or \PowerUnexplained\% of the power-dependent shift. The simulation reproduces the measured reduction of the flux-dependent frequency shift with increasing probe power, including the initial growth of the shift at $\Phi_\mathrm{ext} = 0.5\,\Phi_0$. At higher power the simulated curves cross near \qty{-69}{\dBm}, where the resonance frequency becomes nearly independent of flux, and the sign of the shift then inverts. This is the behavior predicted and observed in Ref.~\onlinecite{wegnerAnalyticalModelReadout2022}: the leading term of \cref{eqn:effective_l} is proportional to $J_1(\phi_\text{rf})$ and vanishes at its first zero. Our measurements extend only to \qty{-73}{\dBm}, so the inversion is a prediction of the simulation that these data do not test.

\subsection{Flux-Ramp IQ Response}
\label{sec:iq_response}

\begin{figure}[tbp]
    \centering
    \includegraphics[width=\columnwidth]{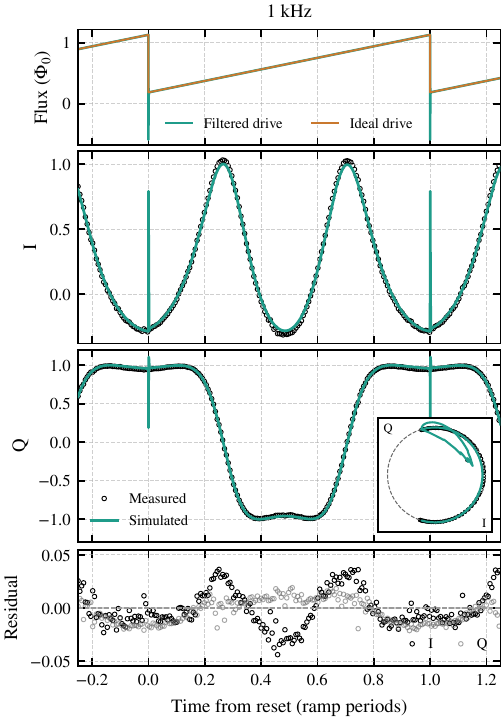}
    \caption{Calibration on the \qty{1}{\kilo\hertz} flux-ramp record over 1.5 periods, starting 0.25 periods before the reset. Top: flux at the SQUID, ideal sawtooth (orange) and filtered by $H(f)$ (teal). Middle rows: measured I and Q (black) and the filtered-drive simulation (teal), in the frame of the simulated resonance circle: centered at the origin, scaled to unit radius, and rotated so that the middle of the quasi-static arc lies at $(1, 0)$; inset, the same record in the IQ plane, on the unit circle (dashed). Bottom: residual of I (black) and Q (gray) in units of the radius (reset bins off scale). $\Phi_\mathrm{reset}$ and the gain, phase and offset of the readout chain are fitted on this record, leaving a residual of \IQFloor\% (rms), and are held fixed at every other ramp rate.}
    \label{fig:iq_calibration}
\end{figure}

\begin{figure*}[tbp]
    \centering
    \includegraphics[width=0.9\textwidth]{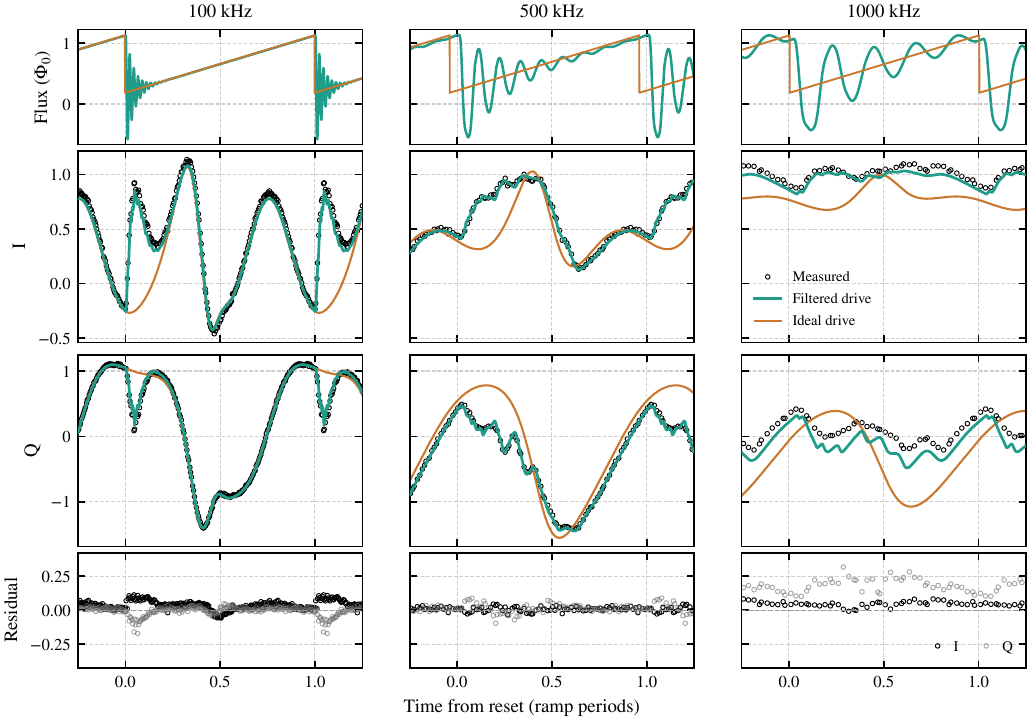}
    \caption{Measured and simulated IQ response at \qty{100}{\kilo\hertz}, \qty{500}{\kilo\hertz}, and \qty{1}{\mega\hertz} ramp rates over 1.5 periods, starting 0.25 periods before the reset. Top: flux at the SQUID, ideal sawtooth (orange) and filtered by $H(f)$ (teal). Middle rows: measured I and Q (black), with the \qty{1}{\kilo\hertz} calibration, in the frame of \cref{fig:iq_calibration}, and the filtered-drive (teal) and ideal-drive (orange) simulations, each aligned in time to the record on its own and otherwise not refitted. Bottom: measured minus the filtered-drive simulation, I (black) and Q (gray), in units of the radius.}
    \label{fig:iq_traces}
\end{figure*}

We simulate the response of the NIST \umux for several flux-ramp rates, and compare the simulations to the measured IQ response. We measure the IQ traces using the homodyne setup described in \cref{sec:hardware}, recording the IQ demodulator outputs with the M2p digitizer, sampling at \qty{40}{\mega\sample\per\second}, and recording over a total of 20 ramp periods. We then average over all 20 periods to extract a single average period of the IQ response. For the probe tone, we used a \qty{-26}{\dBm} tone (at the fridge input, after the splitter) centered at \qty{5515.8}{\mega\hertz}, generated by the ZCU216 Balun-Out board.

To simulate the resonator's response to each ramp rate, we defined an ideal flux ramp, with an amplitude of $\RampAmpPhi\,\Phi_0$. We drive the simulation with this ramp both as the ideal sawtooth and filtered by the transfer function described in \cref{sec:flux_ramp_tf}. We also supplied the simulation with a probe tone at \qty{5515.8}{\mega\hertz}, with a power at the chip of $|a_{\text{in}}|^2 = \qty{\PprobePw}{\pico\watt}$ (\qty{\PprobeChip}{\dBm}, corresponding to \qty{-26}{\dBm} at the fridge input). These simulations use the parameters extracted from the Sep.~26 sweep over resonator 2, shown in \cref{tab:res2_params}. Each ramp rate is simulated over \qty{5}{\micro\second} of settling followed by one ramp period, with a maximum step of $\min(\qty{20}{\nano\second}, T/500)$, where $T$ is the ramp period. 

To calibrate the simulated traces to the measured ones, we use the
\qty{1}{\kilo\hertz} case shown in \cref{fig:iq_calibration}, where the
resonator follows the flux quasi-statically. Over one period of the ideal
ramp, the flux at the SQUID is
\begin{equation}
    \Phi(t) = \Phi_\mathrm{reset} + \RampAmpPhi\,\Phi_0\,\frac{t}{T},
    \qquad 0 \le t < T,
    \label{eqn:ramp_flux}
\end{equation}
where $t$ is the time since the reset. The
amplitude is measured, but the starting flux
$\Phi_\mathrm{reset}$, which sets where on the periodic SQUID response each
ramp begins, is not known in advance. We fit it, together with the gain,
phase and offset of the readout chain, by least squares between the measured
and simulated \qty{1}{\kilo\hertz} traces. After the fit, the two traces
differ by \IQFloor\% of the circle radius (rms). The fitted parameters are then held
fixed at every other ramp rate.

\begin{figure*}[tbp]
    \centering
    \includegraphics[width=\textwidth]{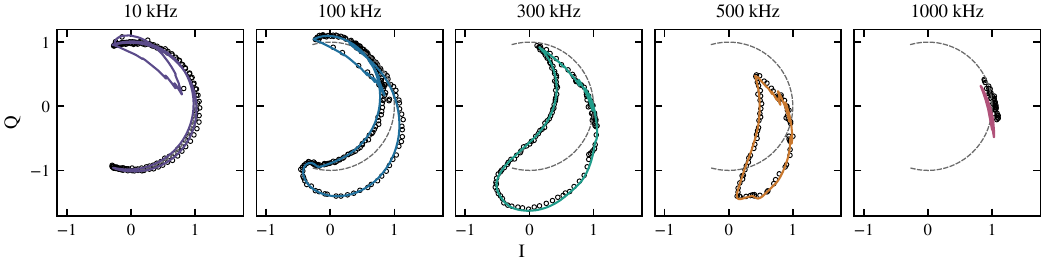}
    \caption{IQ-plane trajectories over one ramp period at five ramp rates (10, 100, 300 and \qty{500}{\kilo\hertz}, and \qty{1}{\mega\hertz}), on common axes, with the \qty{1}{\kilo\hertz} calibration, in the frame of \cref{fig:iq_calibration}. Open circles: measured. Colored lines: filtered-drive simulation. Dashed gray: the quasi-static trajectory along the resonance circle. }
    \label{fig:iq_planes}
\end{figure*}

We then simulate faster ramps, up to \qty{2}{\mega\hertz}, with this calibration unchanged. \Cref{fig:iq_traces} compares the measured IQ traces with both simulations, and \cref{fig:iq_planes} shows the IQ-plane trajectories with the filtered-drive simulation only. The filtered-drive simulation follows the measured traces at all three rates, apart from a constant offset at \qty{1}{\mega\hertz}, also visible in \cref{fig:iq_planes}. The ideal-drive simulation follows most of the \qty{100}{\kilo\hertz} ramp but fails to track the response after the reset, and departs from the measurement throughout at the higher rates. The reset transient is therefore caused primarily by the ringing of the flux line, as described by its transfer function. In the IQ plane, the trajectory leaves the quasi-static arc as the rate increases, which the filtered-drive simulation also reproduces.

\begin{figure}[t]
    \centering
    \includegraphics[width=\columnwidth]{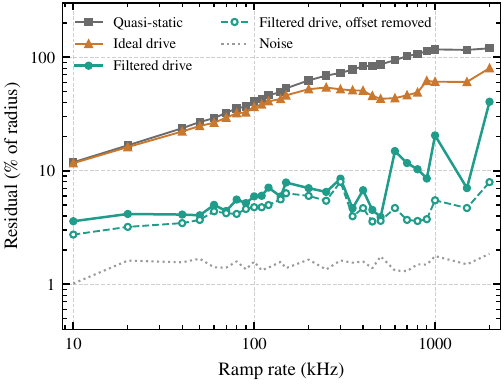}
    \caption{Prediction error against flux-ramp rate. Each point is the rms residual $\epsilon$ over one ramp period, as a percentage of the circle radius, with the \qty{1}{\kilo\hertz} calibration applied unchanged at every rate. Teal circles: filtered-drive simulation; open teal circles, the same with the mean of each residual (the constant offset) removed. Orange triangles: ideal-drive simulation. Gray squares: the quasi-static model, the steady-state $S_{21}(\Phi)$ along the ideal ramp, whose residual is the size of the time-dependent signal. Each model is aligned in time to each record on its own; nothing else is refitted. Dotted: noise of the 20-period average, from the difference of the even- and odd-period averages. From \qty{10}{\kilo\hertz} to \qty{500}{\kilo\hertz} the filtered-drive simulation stays at (\IQResMin{} to \IQResMaxRound)\% (median \IQResMed\%, against a noise of \IQNoiseMed\%), while the quasi-static residual grows from \IQQsLow\% to \IQQsHigh\%.}
    \label{fig:iq_residual}
\end{figure}

\begin{figure*}[tbp]
    \centering
    \includegraphics[width=0.9\textwidth]{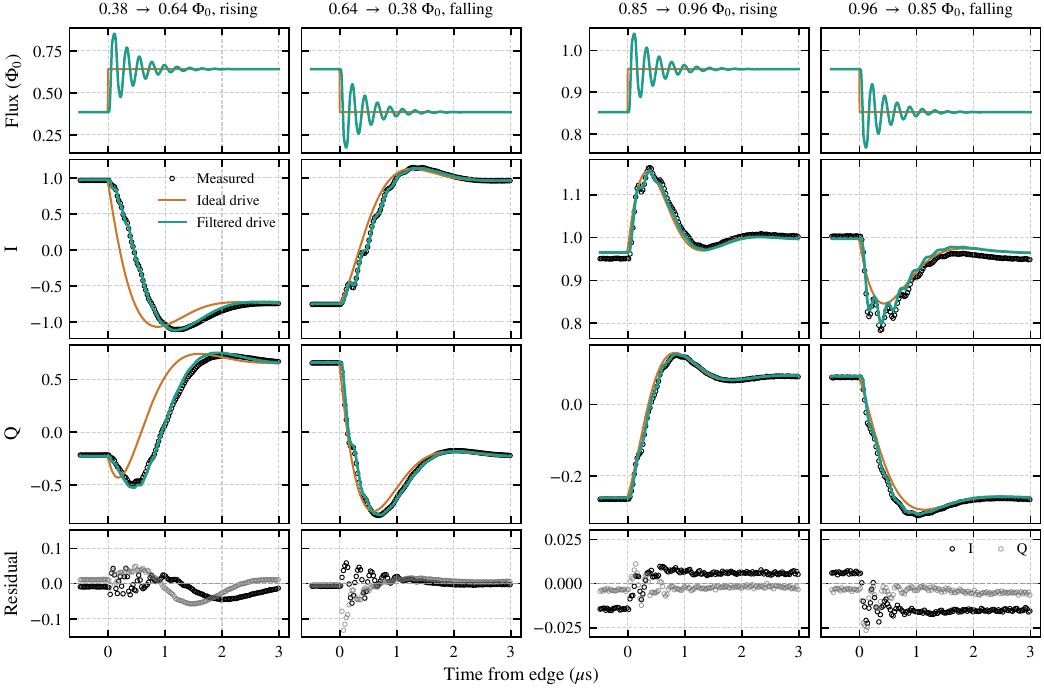}
    \caption{Rising and falling edges of the square-wave pulse records with the largest ($0.38 \leftrightarrow 0.64\,\Phi_0$, left) and the median ($0.85 \leftrightarrow 0.96\,\Phi_0$, right) change in resonance frequency between the two plateaus. Top: flux at the SQUID, ideal square wave (orange) and filtered by $H(f)$ (teal). Middle rows: measured I and Q (black), averaged over 5000 pulses and calibrated on the plateau levels as in \cref{fig:iq_calibration}, with that day's resonance circle centered at the origin, unit radius, and the middle of the arc of the plateau levels at $(1, 0)$, and the filtered-drive (teal) and ideal-drive (orange) simulations, not refitted and both shifted by the time offset of the filtered-drive simulation, common to all records. Bottom: measured minus the filtered-drive simulation, I (black) and Q (gray), in units of the radius.}
    \label{fig:pulse_edges}
\end{figure*}

To see how the error grows with ramp rate, we compute $\epsilon$ over one ramp period at each rate (\cref{fig:iq_residual}) for the quasi-static model, the ideal-drive simulation, and the filtered-drive simulation. Across the different ramp rates, the quasi-static residual grows from \IQQsAllMin\% to \IQQsAllMax\%, and the ideal-drive simulation gives (\IQIdealAllMin{} to \IQIdealAllMax)\%. The filtered-drive simulation stays at (\IQResMin{} to \IQResMaxRound)\% up to \qty{500}{\kilo\hertz}. Above it, the agreement degrades and varies from record to record: (\IQHighMin{} to \IQHighMax)\% from \qty{600}{\kilo\hertz} to \qty{1.5}{\mega\hertz}, and \IQTwoMHz\% at \qty{2}{\mega\hertz}. Removing the mean of each residual brings every rate back to (\IQDemeanMin{} to \IQDemeanMax)\%, the level below \qty{500}{\kilo\hertz}, as seen in \cref{fig:iq_residual}. The rise is therefore caused by a constant offset between the measured and simulated traces, and the shape of the response is still reproduced across all ramp rates. We have not identified the source of the offset. At \qty{2}{\mega\hertz} each period spans only 20 samples, and the anti-aliasing filter of the digitizer, not included in the simulation, also distorts the trace.

\subsection{Square-Wave Pulse Response}
\label{sec:pulses}

As an additional validation of the framework's ability to predict time-domain dynamics, we drove a \qty{25}{\kilo\hertz} square wave (\qty{20}{\micro\second} high, \qty{20}{\micro\second} low) into the flux-ramp input coils using the ZCU216 while driving the resonators with a fixed probe tone at \qty{5515.030}{\mega\hertz}, and measured the IQ response with the same setup as \cref{sec:iq_response}. We supplied square waves at 5 different baseline flux values, and 8 different amplitudes, recording 5000 periods of the square wave per combination. Four records in which the amplitude change had not taken effect were removed, leaving 36 records: 31 pulsed and 5 static (zero amplitude). We folded the 5000 periods into one averaged pulse period for each of the records. Every pulsed record is simulated with both the ideal and the filtered drive, at the same probe power as for the flux ramps, \qty{\PprobeChip}{\dBm} at the chip. For these simulations, we use an $f_0$ and $\phi_{\text{tr}}$ extracted from the same day as the measurements (Oct.~4), as seen in \cref{tab:res2_params}. Each record is simulated over \qty{5}{\micro\second} of settling followed by one \qty{40}{\micro\second} pulse period, with a
maximum step of \qty{20}{\nano\second} to resolve the flux-line ringing.

\begin{figure}[tbp]
    \centering
    \includegraphics[width=\columnwidth]{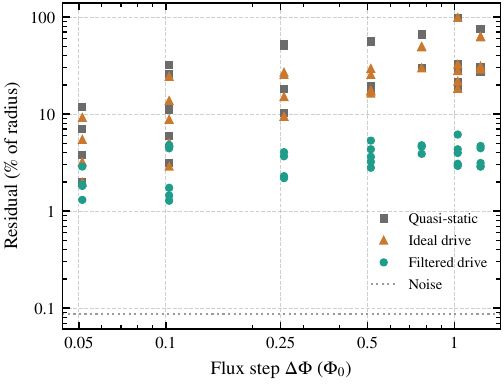}
    \caption{Prediction error against flux step for the 31 pulsed records. Each point is the rms residual over the first \qty{3}{\micro\second} after both edges, $\epsilon$, as a percentage of that day's circle radius, with the plateau calibration; each step size was recorded at several offsets. Teal circles: filtered-drive simulation, at the time shift common to all records. Orange triangles: ideal-drive simulation. Gray squares: the quasi-static model, the steady-state $S_{21}$ switching instantly between the two plateau levels, whose residual is the size of the transient. The ideal-drive simulation and the quasi-static model are each aligned at their own common time shift. Dotted: median noise per \qty{25}{\nano\second} bin of the 5000-pulse average. The filtered-drive simulation stays below \PulseResRelMax\% at every step size (median \PulseResRel\%), against medians of \PulseIdealRel\% for the ideal-drive simulation and \PulseStaticRel\% for the quasi-static model.}
    \label{fig:pulse_residual}
\end{figure}

Comparing the simulated and measured transients requires two things: the flux at the SQUID on each plateau, and the gain, phase and offset of the readout chain. Neither is fitted to the transient.

The flux is measured, not fitted. We recorded the unloaded ZCU216 output directly on the digitizer, with the flux line disconnected. Dividing this voltage by the flux-line resistance of \qty{1.983}{\kilo\ohm} (\cref{sec:flux_ramp_tf}) plus an assumed \qty{50}{\ohm} source impedance gives the coil current, and multiplying by $M_\mathrm{fr}/\Phi_0$ gives the flux of every plateau.

The readout chain is calibrated on the settled plateaus alone. Each plateau level is the average over the last \qty{\PulsePlateau}{\micro\second} of a half-period, long after the transient has decayed. This gives \PulseNLevels{} distinct levels: one pulsed level for each of the 31 pulsed records, and one baseline level for each of the 5 offsets. As for the flux ramps, we fit the gain, phase and offset by least squares between these measured levels and the simulated steady state at the same fluxes. The fit leaves a residual of \PulseCalRel\% of the circle radius (rms), and is applied unchanged to every pulse record. Because only the settled levels enter the calibration, the comparison after each edge tests the transient response alone.

With the calibration fixed, we compare each pulsed record to its simulations over the first \qty{3}{\micro\second} after each edge. A single time shift of \qty{\PulseShift}{\nano\second}, common to all records, accounts for the readout delay. Two example records are shown in \cref{fig:pulse_edges}: the record with the largest change in resonance frequency between its two plateaus, and one of median size. For the large step, the measured response lags the ideal square wave and follows the ringing flux, which the filtered-drive simulation reproduces and the ideal-drive simulation does not. For the small step, the difference is small.

To see how the error depends on the size of the flux step, we compute $\epsilon$ over the first \qty{3}{\micro\second} after both edges of each record (\cref{fig:pulse_residual}) for the quasi-static model, the ideal-drive simulation, and the filtered-drive simulation. Over the 31 pulsed records, the quasi-static model gives a median of \PulseStaticRel\%, and the ideal-drive simulation only improves this to \PulseIdealRel\%, because the overshoot and ringing of the flux after each edge are missing. The filtered-drive simulation gives a median of \PulseResRel\%, and stays below \PulseResRelMax\% at every step size. 

Part of this residual is not dynamic: the \PulseCalRel\% error of the calibration fit is already present on the plateaus, long after the transient has settled. The filtered-drive residual grows only slowly with step size, leveling off above about \qty{0.5}{\Phi_0}, while the quasi-static and ideal-drive residuals grow much faster. For the smallest steps, closest to the small signals of normal TES operation, the filtered-drive residual approaches this calibration error, and the gap between the three models narrows, since a small step produces only a small transient.

\subsection{Summary}
\label{sec:results_summary}

\begin{table}[tbp]
    \centering
    \caption{Summary of the validation. The steady-state tests compare the CMT simulation against a baseline; the time-dependent tests compare the quasi-static model with the ideal-drive and filtered-drive simulations. Residuals are rms, as a percentage of the resonance-circle radius, except for the power dependence, which is an rms frequency shift. The floor is the rms error of the calibration fit: over the \qty{1}{\kilo\hertz} record for the ramps, and over the plateau levels for the pulses. Ramp values are medians over \qty{10}{\kilo\hertz} to \qty{500}{\kilo\hertz}, except the ideal-drive entry, which is a range; pulse values are medians over the 31 pulsed records.}
    \label{tab:results_summary}
    \small
    \setlength{\tabcolsep}{0pt}
    \begin{tabular*}{\columnwidth}{@{\extracolsep{\fill}} l l S[table-format=2.1] c S[table-format=1.1] S[table-format=1.1] @{}}
        \toprule
        Test & \multicolumn{2}{l}{Baseline} & \multicolumn{2}{c}{Simulation} & {Floor} \\
        \midrule
        \multicolumn{6}{@{}l}{\emph{Steady state}} \\
        $S_{21}$ (\%) & free notch fit & \SFitRel & \multicolumn{2}{c}{\SResRel} & {--} \\
        Power (kHz) & no power dep. & \PowerNone & \multicolumn{2}{c}{\PowerRms} & {--} \\
        \addlinespace
        \multicolumn{3}{@{}l}{\emph{Time domain}} & \emph{ideal} & {\emph{filtered}} & \\
        Flux ramps (\%) & quasi-static & \IQQsMed & \IQIdealMin{} to \IQIdealMax & \IQResMed & \IQFloor \\
        Pulses (\%) & quasi-static & \PulseStaticRel & \PulseIdealRel & \PulseResRel & \PulseCalRel \\
        \bottomrule
    \end{tabular*}
\end{table}

Validating the simulation framework against measurements shows that it predicts both the steady-state response of the resonator and the time-dependent response to flux transients (\cref{tab:results_summary}). It reproduces the static $S_{21}$ with an error comparable to a free notch fit, and reduces the rms error in the power-dependent frequency shift by roughly a factor of twelve compared with a model with no power dependence. For the flux ramps and square-wave pulses, the filtered-drive simulation reduces the error of the quasi-static model by about a factor of eight. The ideal-drive simulation recovers little of this improvement, so the transient response is set mainly by the flux line, rather than by the resonator.

For the flux ramps, the filtered-drive error stays within (\IQResMin{} to \IQResMaxRound)\% up to \qty{500}{\kilo\hertz}. Above this, an unexplained constant offset appears between the measured and simulated traces; with it removed, the error returns to (\IQDemeanMin{} to \IQDemeanMax)\%, so the shape of the response is still reproduced. For the square-wave pulses, the median error over the first \qty{3}{\micro\second} after each edge is \PulseResRel\% (at most \PulseResRelMax\%), compared with a calibration-fit error of \PulseCalRel\%.

\section{Conclusion}
\label{sec:conclusion}

We present this simulation framework as an open-source tool for understanding resonator dynamics, to help design solutions for reducing transients and increasing sampling rates in multiplexed detector arrays. To validate the framework, we measured a NIST-fabricated \umux device, and compared the measurements to predictions made by the framework. In the steady-state regime, the framework reproduced the $S_{21}$ lineshape with an error comparable to a notch-resonator fit, and the RF-induced power dependence of the resonance frequency.

Using this framework, we simulated a resonator's response to sawtooth flux ramps and square-wave flux pulses and compared it with measurements using three models: a quasi-static model, the simulation driven by the ideal flux waveform, and the simulation driven through the measured transfer function of the twisted-pair flux line. With the transfer function applied, the simulation reproduced the measured IQ traces with an rms error about eight times smaller than the quasi-static model. Driving the simulation with the ideal waveform recovered little of this improvement.

We obtained this transfer function from a differential impedance measurement with a VNA\@. Because this measurement was not fitted to any of the IQ data, the agreement with the IQ traces is an independent prediction rather than a fit. Since the ideal waveform does not reproduce the ringing after each reset, this transient is primarily caused by the flux-line transfer function. We showed that this transfer function is measurable and its effect is predictable, which means the transient can be accounted for and possibly reduced in experiments. For example, other types of flux lines such as coaxial cabling may reduce the ringing; we leave this for future work. Pre-distorting the ramp with the inverse transfer function may also suppress it, and is the subject of ongoing work. 

The simulation framework could also be used as a design tool, for iterating and exploring the design of resonator bandwidth, coupling and flux-line choice in simulation before fabricating devices. As mentioned in \cref{sec:sim_framework}, a single ramp period or pulse simulates in about a second or less, so hundreds of simulations exploring a parameter space can run in minutes.

In this work we focused on a single resonator channel of a single \umux device. Future work could characterize the errors across a number of channels, or explore the dependence of these errors on specific \umux parameters. Additionally, the source of the constant offset in the IQ traces at ramp rates above \qty{500}{\kilo\hertz} is not yet identified. The framework itself can be extended to include sources of noise, crosstalk mechanisms, and coupling to detector simulations. 

In summary, this time-domain simulation framework based on coupled-mode theory predicts the measured IQ response of a \umux resonator for input flux signals, capturing both the finite response time of the resonator and the transient that follows each flux-ramp reset. Once the flux-line transfer function is measured, this transient is a predictable part of the signal. It can then be reduced through the design of the flux line and the resonators, or modeled such that the part of each ramp period now discarded is recovered. Either route raises the sampling rate of large \umux arrays, benefiting the low-energy searches for new physics that motivate this work.

\begin{acknowledgments}
The authors thank NIST for providing the \umux chip and housing, and for permission to publicly share the data for this device.
This material is based upon work supported by the U.S. Department of Energy, Office of Science, Office of Nuclear Physics, under Award No.~DE-SC0021245, and by the U.S. National Science Foundation (NSF) Research Traineeship program under Grant No.~DGE-2125899.
L.A.W. also acknowledges support from the ARCS Foundation Colorado Chapter.
Any opinions, findings, and conclusions or recommendations expressed in this material are those of the authors and do not necessarily reflect the views of the National Science Foundation.
Certain commercial equipment, instruments, or materials are identified in this paper in order to specify the experimental procedure adequately. Such identification is not intended to imply recommendation or endorsement by the National Institute of Standards and Technology, nor is it intended to imply that the materials or equipment identified are necessarily the best available for the purpose.
\end{acknowledgments}

\section*{Author Declarations}
\subsection*{Conflict of Interest}
The authors have no conflicts to disclose.

\subsection*{Author Contributions}
\textbf{Luke A. Wanner:} Conceptualization (lead); Methodology (lead); Software (lead); Investigation (lead); Formal analysis (lead); Validation (lead); Visualization (lead); Data curation (lead); Writing -- original draft (lead); Writing -- review \& editing (lead).
\textbf{Morgan Kasch:} Software (supporting); Resources (supporting).
\textbf{John A. B. Mates:} Resources (equal); Methodology (supporting); Writing -- review \& editing (supporting).
\textbf{Douglas A. Bennett:} Resources (equal); Writing -- review \& editing (supporting).
\textbf{Wouter Van De Pontseele:} Supervision (lead); Funding acquisition (lead); Project administration (lead); Writing -- review \& editing (supporting).

\section*{Data Availability Statement}
The simulation framework is openly available at \url{https://github.com/QTSF-Mines/umux-cmt}. The measurement data that support the findings of this study are available from the corresponding author upon reasonable request.

\bibliography{refs}

\end{document}